\ifdefined\LocalProof
  \documentclass[10pt,letterpaper,twocolumn]{article}
  \usepackage[margin=0.76in,columnsep=0.25in]{geometry}
  \usepackage{amsmath,amssymb}
  \usepackage[super,sort&compress,numbers]{natbib}

\else
  \documentclass[aip,jap,reprint,amsmath,amssymb,floatfix]{revtex4-2}
\fi
\usepackage{booktabs,graphicx,hyperref}
\hypersetup{hidelinks,pdftitle={Microscopic Modeling of High-Field Electron Transport in Cryogenic FDSOI MOSFETs},pdfauthor={Gerard Ghibaudo}}
\newcommand{\JAPTitle}{Microscopic Modeling of High-Field Electron Transport in Cryogenic FDSOI MOSFETs}
\newcommand{\JAPAuthor}{Gerard Ghibaudo}
\newcommand{\JAPAffiliation}{Univ. Grenoble Alpes, CNRS, Grenoble INP-Minatec, CROMA, Parvis Louis Neel, 38000 Grenoble, France}
\newcommand{\JAPAbstract}{%
A multisubband hot-electron model is developed for stationary homogeneous transport in fully depleted silicon-on-insulator (FDSOI) inversion layers at cryogenic temperatures. The model combines fixed quantum confinement, Fermi--Dirac statistics, microscopic acoustic phonon interactions, intervalley deformation potentials and elastic momentum relaxation. Coupled energy and momentum balances are solved using a displaced Fermi--Dirac distribution. At a sheet density of $4.1\times10^{12}$ cm$^{-2}$ and a lattice temperature of 4.2 K, an electron temperature of 2000 K yields a drift velocity of approximately $10^7$ cm/s at 57 kV/cm for the Jacoboni-Reggiani (JR) intervalley parameterization. Substantial electron heating occurs already near 1 kV/cm, while mobility remains close to its low-field value. The momentum balance yields a generalized Matthiessen relation for the effective mobility. At the same density, lattice temperature and fixed confinement, varying the low-field mobility from 500 to 3000 cm$^2$/Vs reveals a weak dependence of the fitted saturation velocity on initial mobility, but a marked dependence of the field-degradation exponent. A reduced compact model with constant saturation velocity and a logarithmic mobility dependence of the exponent reproduces the calculated characteristics with RMS deviations below 2.3\%. Comparison with historical measurements gives reasonably good agreement for saturation velocities. The calculated near-equilibrium cooling per electron at 1.7--2.2 K exceeds the extrapolated experimental values by factors of about 34--35; the origin of this discrepancy remains unresolved.}
\begin{document}
\ifdefined\LocalProof
  \twocolumn[%
    \begin{center}
      {\LARGE\bfseries \JAPTitle\par}
      \vspace{9pt}
      {\large \JAPAuthor\par}
      \vspace{3pt}
      {\small \JAPAffiliation\par gerard.ghibaudo@gmail.com\par}
      \vspace{5pt}
      {\small December 2026\par}
    \end{center}
    \begin{minipage}{\textwidth}
      \small\textbf{Abstract.} \JAPAbstract
    \end{minipage}
    \vspace{17pt}
  ]
\else
  \title{\JAPTitle}
  \author{\JAPAuthor}
  \email{gerard.ghibaudo@gmail.com}
  \affiliation{\JAPAffiliation}
  \date{December 2026}
  \begin{abstract}
  \JAPAbstract
  \end{abstract}
  \maketitle
\fi
\section{Introduction}
High-field electron transport in silicon inversion layers has been investigated since the pioneering measurements of Fang and Fowler \cite{fang}. Bulk silicon velocity measurements and transport reviews established the importance of phonon scattering and field-dependent mobility \cite{canali,jacoboni}. Early inversion-layer theories explicitly addressed electron heating and subband repopulation using effective-temperature distributions \cite{hess,ferryhot}; low-temperature nonohmic measurements also provided evidence for acoustic phonon energy relaxation \cite{neugebauer}. Studies of short-channel MOSFETs highlighted the distinction between stationary drift and velocity overshoot \cite{rais}, while Monte Carlo simulations provided a more detailed treatment of confined carrier transport \cite{fischetti}.

Hess and Sah \cite{hess} solved the two-dimensional Boltzmann equation in the diffusion approximation and compared effective-temperature predictions with warm-carrier measurements. They emphasized that a thermal distribution can overestimate the population capable of emitting optical phonons when inelastic scattering dominates. Ferry \cite{ferryhot} subsequently included acoustic and intervalley energy and momentum relaxation, surface roughness, potential fluctuations and subband repopulation in a drifted Maxwellian description at 77 and 300 K. The present closure is an extension of this historical approach, rather than a new solution of the full Boltzmann equation. In particular, the common electron temperature and drift parameter are assumptions, not independently established consequences of electron--electron scattering.

Cryogenic CMOS has renewed relevance for low-temperature electronics and quantum-device control \cite{balestra,beckers}. In fully depleted silicon-on-insulator (FDSOI) devices, quantum confinement and carrier degeneracy complicate the description of nonohmic transport. Electrothermal modeling \cite{electrothermal} addresses heat transport and lattice self-heating; the present work instead considers electron heating at a prescribed lattice temperature. Even with a cold phonon bath, the electron distribution may acquire a substantially higher effective temperature because energy transfer to phonons is finite.

The present framework combines multisubband Poisson--Schr\"odinger confinement, Fermi--Dirac statistics, microscopic acoustic phonon dispersion and polarization data, intervalley deformation potentials, and coupled energy and momentum balances. Unlike the earlier drifted Maxwellian treatment \cite{ferryhot}, the closure retains Pauli blocking and a common displaced Fermi--Dirac distribution. The objective is to quantify the stationary nonlinear response under a spatially uniform longitudinal field at fixed sheet density, confinement and lattice temperature, separately from contact cooling, velocity overshoot and lattice self-heating. For example, a drain voltage of 0.1 V across a 50 nm channel corresponds to an average longitudinal field of 20 kV/cm ($V_d/L$). This illustrates the practical relevance of high fields at low drain voltages, without implying a uniform local field or local thermal equilibrium in an actual short-channel device. Particular attention is given to the distinct roles of acoustic and intervalley processes, the onset of velocity quasi-saturation, and compact representations of the computed characteristics.
The main calculations are performed at a lattice temperature of 4.2 K. Additional calculations at 77 and 300 K, restricted to electron temperatures up to 1000 K, are used to investigate the lattice-temperature dependence of the fitted saturation velocity and to facilitate comparison with published experimental data.
\section{Device structure and thermodynamic framework}
\subsection{Device structure and quantum confinement}
\begin{figure}[ht]\centering\includegraphics[width=\columnwidth,trim=0 12bp 0 15bp,clip]{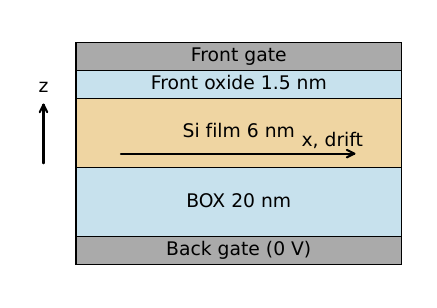}\caption{Schematic FDSOI cross section (not to scale). The transverse coordinate is $z$ and the drift direction is $x$.}\label{device}\end{figure}
\begin{figure*}[t]\centering\includegraphics[width=\textwidth]{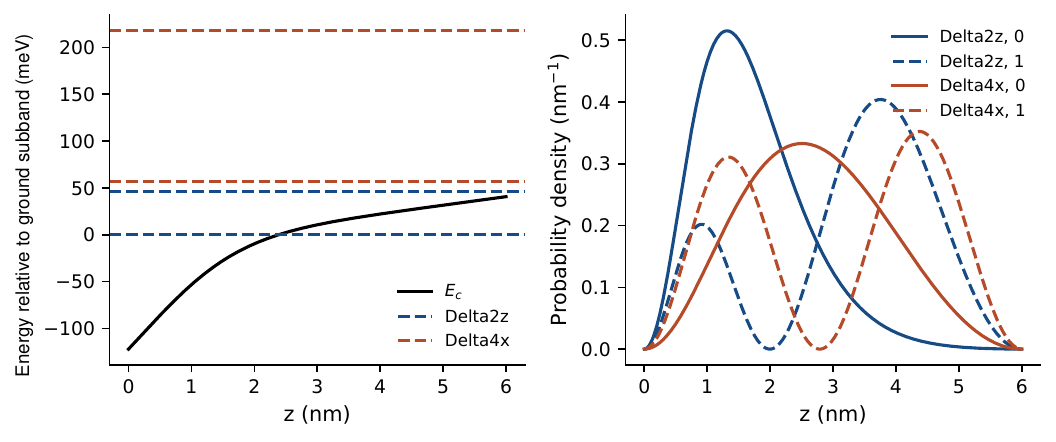}\caption{Conduction-band profile and low-lying subband energies (left); probability densities of the first two states in the $\Delta_{2z}$ and $\Delta_{4x}$ groups (right); the $\Delta_{4y}$ confinement states coincide with those of $\Delta_{4x}$, as a function of the transverse coordinate $z$.}\label{levels}\end{figure*}

The quantum confinement and two-dimensional density of states follow the standard inversion-layer framework \cite{ando,stern,howard}. Figure~\ref{device} illustrates the reference structure, which has a 6 nm silicon film, a 1.5 nm front oxide and a 20 nm buried oxide, with zero back-gate bias. The front-gate bias is approximately 1.035 V, corresponding to strong inversion. The reference sheet density is $n_s=4.1\times10^{12}$ cm$^{-2}$. The confinement profile is obtained from a Poisson--Schr\"odinger calculation and subsequently held fixed during electron heating. Three valley groups, $\Delta_{2z}$, $\Delta_{4x}$ and $\Delta_{4y}$, are represented with spin and valley multiplicities of two each. The in-plane masses in units of the free electron mass are $(0.19,0.19)$, $(0.916,0.19)$ and $(0.19,0.916)$, respectively. The lowest excited $\Delta_2$ subband is 46.40 meV above the ground state, and the lowest $\Delta_4$ subbands are 56.92 meV above it.
The reference Poisson--Schr\"odinger profile retains 12 confinement states per valley group (36 subbands in total, before spin and equivalent-valley multiplicities). Their populations are determined self-consistently by the common chemical potential at fixed sheet density. The number of transitions included in the microscopic collision integrals depends on electron temperature. The transverse envelope functions obey
\begin{equation}
[-\tfrac{\hbar^2}{2}\partial_z(m_z^{-1}\partial_z)+E_c(z)]\psi_i=E_i\psi_i,
\end{equation}
where $m_z$ is the confinement mass and $E_c$ the conduction-band potential determined by Poisson's equation. Each envelope is normalized to unity. Figure~\ref{levels} shows the calculated conduction-band profile, low-lying subband edges and normalized probability densities.

\subsection{Multisubband electron statistics}
For subband $i$, with edge $E_i$ and density-of-states mass $m_{di}=\sqrt{m_{xi}m_{yi}}$, the sheet population is calculated from
\begin{equation}
n_i=D_i k_BT_e\ln(1+e^{\eta_i}),\quad D_i=\frac{g_i m_{di}}{2\pi\hbar^2}.
\end{equation}
Here $D_i$ is the two-dimensional density of states per unit area and energy, $g_i=g_sg_v=4$, $k_B$ is Boltzmann's constant, $\hbar$ the reduced Planck constant, and $T_e$ the electron temperature. The masses $m_{xi},m_{yi}$ refer to the two in-plane directions, and $E_F$ is the chemical potential at finite electron temperature. Here $\eta_i=(E_F-E_i)/(k_BT_e)$. The chemical potential is determined from $\sum_i n_i=n_s$. At zero drift and zero temperature, the ground-subband Fermi energy is 25.87 meV, corresponding to the Fermi temperature $T_F=(E_F(0)-E_0)/k_B=n_s/(D_0 k_B)\simeq300$ K. The electron gas is strongly degenerate for $T_e\ll T_F$ and approaches the nondegenerate regime for $T_e\gg T_F$, with progressive occupation of excited subbands.
\subsection{Electronic energy and heat capacity} The zero-drift internal energy per unit area is given by
\begin{equation}
U=\sum_i [E_i n_i+D_i(k_BT_e)^2 F_1(\eta_i)],
\end{equation}
where the first-order Fermi--Dirac integral $F_1(\eta)=\int_0^\infty x/(1+e^{x-\eta})\,dx$. At fixed density and confinement, the electronic heat capacity per unit area (J m$^{-2}$ K$^{-1}$) is defined by $C_e=(\partial U/\partial T_e)_{n_s,\{E_i\}}$. Defining $A_j=\sum_i D_i\int_{E_i}^\infty (E-E_F)^j(-\partial f/\partial E)dE$, one obtains\begin{equation} C_e=\frac{1}{T_e}(A_2-A_1^2/A_0).\end{equation} This expression includes redistribution among subbands. In the degenerate single-subband (metallic statistics) limit it reduces to $\pi^2 D_0 k_B^2T_e/3$.
\section{Displaced Fermi--Dirac distribution}
\begin{figure*}[t]\centering\includegraphics[width=\textwidth]{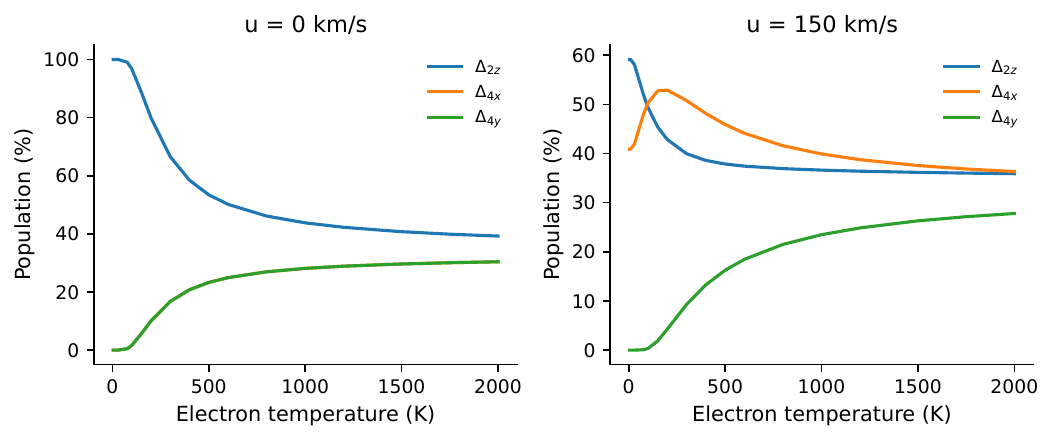}\caption{Valley-group populations (percent of total sheet density) versus electron temperature at zero drift (left) and at a prescribed drift of 150 km/s (right). The vertical scales differ. The prescribed velocity illustrates redistribution and is not a stationary high-field prediction.}\label{populations}\end{figure*}

Following the effective-temperature approach to high-field transport \cite{conwell,lundstrom,ferryhot}, a common drift velocity $u$, induced by the uniform longitudinal electric field of magnitude $F$, is introduced through the distribution function below. The $x$ axis points along the electron force, so the physical electric field is $-F\hat{\mathbf x}$ and $q>0$ denotes the elementary charge. The distribution function is thus given by
\begin{equation}
f_i(\mathbf k)=\left[1+\exp\frac{E_i+\epsilon_i(\mathbf k)-\hbar k_xu-E_F}{k_BT_e}\right]^{-1}.
\end{equation}
Here $\mathbf k$ is the in-plane wave vector. For parabolic bands $\epsilon_i=\hbar^2k_x^2/(2m_{xi})+\hbar^2k_y^2/(2m_{yi})$. Completing the square gives
\begin{align}
E_i+\epsilon_i-\hbar k_xu={}&E_i-m_{xi}u^2/2\\
&+\frac{\hbar^2(k_x-m_{xi}u/\hbar)^2}{2m_{xi}}+\frac{\hbar^2 k_y^2}{2m_{yi}}.\nonumber
\end{align}
The displacement can be interpreted as a valley-dependent effective subband edge,
\begin{equation}
E_i^{\mathrm{eff}}=E_i-\frac{1}{2}m_{xi}u^2.
\end{equation}
This is a statistical shift in the displaced distribution, not a change in the electrostatic confinement potential. For two subbands the effective separation is $E_j-E_i-(m_{xj}-m_{xi})u^2/2$. Consequently, the drift favors the valley with the larger mass along the force direction, even though its transverse confinement energy is unchanged. The population is thus expressed as
\begin{equation}
n_i=D_i k_BT_e\ln[1+\exp(\tilde\eta_i)],
\quad \tilde\eta_i=\frac{E_F-E_i+m_{xi}u^2/2}{k_BT_e}.
\end{equation}
The common chemical potential $E_F(T_e,u)$ is determined from $\sum_i n_i=n_s$. Each parabolic subband has mean velocity $u$. Figure~\ref{populations} illustrates the combined influence of electron heating and drift on valley repopulation. At zero drift, increasing electron temperature progressively populates the higher-energy $\Delta_4$ valleys, with identical populations for the $\Delta_{4x}$ and $\Delta_{4y}$ groups. At finite drift, this symmetry is broken because the effective subband energy is lowered by an amount proportional to the longitudinal effective mass. Consequently, the $\Delta_{4x}$ valleys, which have the largest effective mass along the transport direction, become preferentially populated. This redistribution is particularly pronounced at intermediate electron temperatures and may significantly influence momentum relaxation and high-field transport. At 300 K its population fraction increases from 0.167 to 0.508 as the prescribed drift increases from zero to 150 km/s. At 2000 K the zero-drift populations of the three groups are 0.3923, 0.3038 and 0.3038; at 150 km/s they become 0.3589, 0.3633 and 0.2779. This redistribution reflects the change in effective separation: the separation of the heavy longitudinal-mass valley from the ground valley decreases from 56.9 to 10.5 meV at 150 km/s. The $\Delta_{4y}$ group has the same longitudinal mass as $\Delta_{2z}$ and therefore experiences no relative drift-induced edge shift with respect to that group. Its population can nevertheless change through the common chemical potential and the density constraint. In the nondegenerate limit, the population ratio of two subbands tends to $(D_j/D_i)\exp[-(E_j^{\mathrm{eff}}-E_i^{\mathrm{eff}})/(k_BT_e)]$. Thus the relative influence of the drift-induced splitting decreases at sufficiently high $T_e$ for fixed $u$. These prescribed-drift states are not necessarily stationary solutions. The displaced distribution assumes that internal equilibration is sufficiently rapid to describe all subbands by a common electron temperature and drift velocity. These two parameters are determined by the energy and momentum balances, rather than by solving the full wave-vector-dependent Boltzmann equation. Nonthermal distortions, additional anisotropy and valley-dependent electron temperatures are therefore outside the present approximation (see Sec.~\ref{limitations}).
\section{Microscopic acoustic scattering}
\begin{figure}[t]\centering\includegraphics[width=\columnwidth]{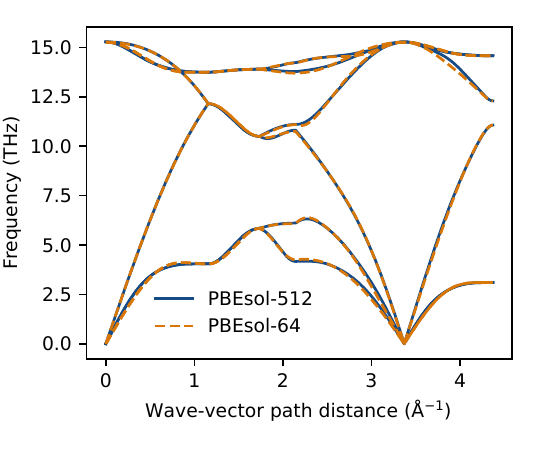}\caption{PBEsol phonon dispersion curves for 64- and 512-atom supercells along the $\Gamma$--X--W--K--$\Gamma$--L path, plotted versus cumulative wave-vector path distance.}\label{dispersion}\end{figure}

\begin{figure}[ht]\centering\includegraphics[width=\columnwidth]{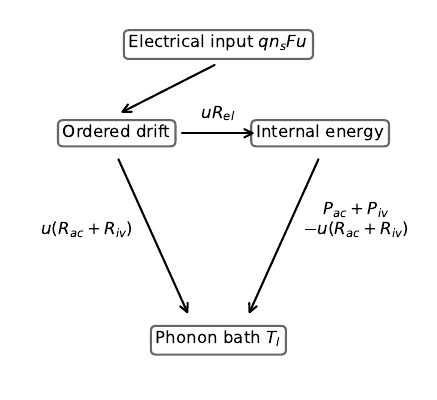}\caption{Conceptual diagram of stationary energy exchanges. Signed internal cooling terms may be negative; the total power in the lattice reference frame delivered to the bath equals electrical input.}\label{energy}\end{figure}

The deformation-potential formulation follows the established theory of nonpolar and anisotropic many-valley semiconductors \cite{bardeen,herring,ziman}, with confined-state overlap factors \cite{kelly,price,cantrell1,cantrell2,smithbutcher}. Acoustic phonons are treated as an equilibrium three-dimensional bath at lattice temperature $T_l$. The harmonic interatomic force constants of bulk silicon were reconstructed from the silicon example dataset distributed with phono3py \cite{phonoexample,togolife,togo23,togoreview}. The accompanying README identifies VASP and the PBEsol exchange--correlation functional \cite{pbesol}, with a plane-wave cutoff of 300 eV and a $2\times2\times2$ off-Gamma electronic sampling mesh for the standard supercell. Harmonic supercells of 64 and 512 atoms were considered, with a 64-atom third-order supercell in the source example. Phonon dispersion relations, polarization vectors and group velocities were subsequently calculated using phonopy \cite{togo15,togo23}. Two acoustic descriptions are distinguished. M1 is the anisotropic elastic-continuum reference with linear acoustic dispersion, $\omega_{\lambda\mathbf Q}=c_\lambda(\widehat{\mathbf Q})Q$, and polarization eigenvectors obtained from the Christoffel equation. The cubic elastic constants used for M1 are $C_{11}=158.485$, $C_{12}=66.142$, and $C_{44}=71.771$ GPa. M2-VG uses the microscopic harmonic frequencies, polarization vectors and group velocities from the 512-atom model. M2-VG was retained for microscopic transport; M1 provides a reference for the low-temperature acoustic limit. These acoustic labels are independent of JR and POP, which identify alternative intervalley parameter sets. Figure~\ref{dispersion} compares the archived dispersions for 64- and 512-atom supercells. The reduced squared deformation-potential matrix element, following the general deformation-potential and confined-electron formalism \cite{herring,price,cantrell1,cantrell2}, is given by
\begin{equation}
\label{eq:acmatrix}\mathcal M_{ij,\lambda}^2=\frac{\hbar Q^2}{2\rho\omega_{\lambda\mathbf Q}}|D_{\lambda\mathbf Q}|^2 |I_{ij}(Q_z)|^2,
\end{equation}
Here $\rho$ is the silicon mass density, $\mathbf Q=(q_x,q_y,Q_z)$ the phonon wavevector, $Q=|\mathbf Q|$, $\lambda$ the branch index, and $\omega_{\lambda\mathbf Q}$ its angular frequency. The directional deformation potential for valley axis $\widehat{\mathbf v}$ is
\begin{align}
D_{\lambda\mathbf Q}^{(v)}={}&\Xi_d(\widehat{\mathbf Q}\cdot\mathbf e_{\lambda\mathbf Q})\nonumber\\
&+\Xi_u(\widehat{\mathbf Q}\cdot\widehat{\mathbf v})
(\mathbf e_{\lambda\mathbf Q}\cdot\widehat{\mathbf v}),
\label{eq:dirdef}
\end{align}
where $\widehat{\mathbf Q}=\mathbf Q/Q$ and $\mathbf e_{\lambda\mathbf Q}$ is the phonon polarization vector (the collective acoustic polarization for M2-VG). The dilation and uniaxial potentials are $\Xi_d=1.1$ eV and $\Xi_u=10.5$ eV. The mass density used in the microscopic phonon generator and the intervalley calculations is $\rho=2325.776$ kg m$^{-3}$. The overlap integral reads
\begin{equation} I_{ij}(Q_z)=\int dz\,\psi_j^*(z)e^{iQ_z z}\psi_i(z).\end{equation}
Its squared modulus is the confinement form factor. The normalized envelopes describe initial and final subbands, including $i=j$ and $i\ne j$. The phonon integration includes three acoustic branches and spectral panels extending to 9 nm$^{-1}$. The confinement overlap and anisotropic in-plane masses enter each allowed intravalley transition.
Fermi's golden rule gives the absorption and emission rates as
\begin{align}
W_{a b}^{+}&=\frac{2\pi}{\hbar}|M_{ab}|^2 N_l\delta(E_b-E_a-\hbar\omega),\\
W_{a b}^{-}&=\frac{2\pi}{\hbar}|M_{ab}|^2 (N_l+1)\delta(E_b-E_a+\hbar\omega),
\end{align}
where $M_{ab}$ is the volume-normalized matrix element, $E_a,E_b$ the electronic state energies, and $N_l=[\exp(\hbar\omega/k_BT_l)-1]^{-1}$. Pauli factors multiply the rates when computing occupied-to-empty transitions. For an absorption-connected pair of states $a,b$ with $E_b-E_a=\hbar\omega$, define the net emission factor
\begin{equation}
B=f_b(1-f_a)(N_l+1)-f_a(1-f_b)N_l.
\end{equation}
For each ordered subband pair $(i,j)$ within a given valley group, the initial and final electronic states are denoted by $a=(i,\mathbf k)$ and $b=(j,\mathbf k+\mathbf q)$, respectively. The reduced squared electron--phonon matrix element, defined by Eq.~\eqref{eq:acmatrix}, has units of J$^2$ m$^3$. Using continuum normalization for both electronic and phonon states, the elementary transition measure per unit area is calculated from \cite{ziman,price}
\begin{align}
d\Gamma_{ij,\lambda}={}&\frac{2\pi}{\hbar}g_i\mathcal M_{ij,\lambda}^2\nonumber\\
&\times\delta(E_b-E_a-\hbar\omega)\frac{d^2k}{(2\pi)^2}\frac{d^3Q}{(2\pi)^3}.
\end{align}
Here $g_i=g_sg_v=4$ counts spin and equivalent initial valleys; intravalley scattering preserves both. Each absorption-connected pair includes its reverse emission through $B$, without an additional emission multiplicity. The net energy loss per unit area and the longitudinal momentum loss per unit area and time are denoted by $P_{ac}$ and $R_{ac}$, respectively. Their collision integrals, corresponding to the energy and momentum moments of scattering \cite{hess,ferryhot,price}, are given by
\begin{align}P_{ac}&=\sum_{ij,\lambda}\int\hbar\omega B\,d\Gamma_{ij,\lambda},\\R_{ac}&=\sum_{ij,\lambda}\int\hbar q_x B\,d\Gamma_{ij,\lambda}.\end{align}
They correspond to the net energy and longitudinal momentum transferred to the phonons per unit area and time (W/m$^2$ and N/m$^2$). At zero drift detailed balance gives zero net power when $T_e=T_l$. Under longitudinal reflection symmetry, reversing the field reverses momentum transfer but not energy transfer. Thus $P_{ac}(-u)=P_{ac}(u)$ and $R_{ac}(-u)=-R_{ac}(u)$. So, near zero drift velocity, $P_{ac}=P_{ac}^{(0)}+a_2u^2+O(u^4)$ and $R_{ac}=\Lambda_{ac}u+b_3u^3+O(u^5)$. The thermal part of the acoustic energy transfer is $P_{ac}-uR_{ac}$; it can be negative even while net power to the phonons is positive. In that case the loss of ordered drift energy exceeds the energy delivered to the bath, and the difference increases the internal electronic energy. The energy moment in the electron drift reference frame is obtained by subtracting $u$ times the momentum moment from the energy moment in the lattice reference frame. A negative value of $P_{ac}-uR_{ac}$ is therefore compatible with positive cooling in the lattice reference frame. Figure~\ref{energy} summarizes the stationary energy flows.
\section{Detailed balance and phase-space reduction}
At zero drift, $f_b(1-f_a)=e^{-\hbar\omega/k_BT_e} f_a(1-f_b)$. Therefore, the net emission factor is $f_a(1-f_b)[e^{-x_e}-e^{-x_l}]/[1-e^{-x_l}]$, with $x_{e,l}=\hbar\omega/k_BT_{e,l}$. This expression has the correct sign for electron cooling. For same-valley parabolic bands, the energy delta function fixes the longitudinal transformed momentum $k_\parallel=m_d(\hbar\omega-E_j+E_i)/(\hbar^2q_*)-q_*/2$, where $q_*^2=m_d(q_x^2/m_x+q_y^2/m_y)$. In this section, the remaining transverse phase-space integral is denoted by $A_0=\int_{-\infty}^{\infty} f_a(1-f_b)\,dk_\perp$, where $k_\perp$ is the transverse component in the mass-scaled coordinates. It measures the available occupied-to-empty electronic phase space, including Pauli blocking, and is evaluated by numerical integration near the Fermi edges. Under drift, the energy difference in the occupation arguments becomes $\hbar\omega-\hbar q_xu$, while the physical phonon energy in the power balance remains $\hbar\omega$.
Following the confined-electron phase-space treatment \cite{price,cantrell1,cantrell2}, our zero-drift reduction of the energy-conserving delta function yields the acoustic cooling power
\begin{equation}
 P_{ac}^{(0)}=\sum_{ij,\lambda}\int\frac{D_i\mathcal M_{ij,\lambda}^2\omega}{q_*}A_0\frac{e^{-x_e}-e^{-x_l}}{1-e^{-x_l}}\frac{d^3Q}{(2\pi)^3},
\end{equation}
where $D_i=g_i m_d/(2\pi\hbar^2)$. 
\section{Intervalley and elastic scattering}
Opposite-valley transitions ($g$) and perpendicular-valley transitions ($f$) are included using two sets of deformation-potential parameters, denoted JR and POP, whose numerical values are summarized in Table~\ref{tab:intervalley}. The POP parameters are taken from Pop et al. \cite{pop}, while the JR parameterization is based on the historical Monte Carlo literature \cite{jr}. The JR energies correspond to the phonon temperatures tabulated by Jacoboni and Reggiani \cite{jr}; the adopted deformation potentials are listed explicitly in Table~\ref{tab:intervalley}. Both sets are used here in a dispersionless confined-state approximation, not as full reproductions of the bulk models. Related deformation-potential treatments are discussed in \cite{strain}. For a dispersionless mode $\nu$, the reduced two-dimensional squared matrix element in the deformation-potential approximation \cite{pop,jr,strain} is
\begin{equation}\mathcal M_{ij,\nu}^2=\frac{\hbar D_\nu^2}{2\rho\omega_\nu}\int |\psi_i|^2|\psi_j|^2 dz,\end{equation}
where $D_\nu$ is the intervalley deformation potential (eV/\AA) and $\omega_\nu$ the mode frequency. The $g$ process connects opposite valleys, while $f$ processes connect perpendicular valley axes. Per initial valley the multiplicity is one for $g$ and two for each perpendicular axis for $f$. The envelope momentum transfer, rather than the full separation between valley centers, is used for the drift momentum balance. Angular occupation and momentum moments of the displaced distribution are integrated over energy shells, retaining Pauli blocking. Elastic scattering is represented by $R_{el}=\Lambda_{el}u$, with $\Lambda_{el}=0.0689677$ kg m$^{-2}$ s$^{-1}$ calibrated to the reference low-field mobility. The elastic coefficient is adjusted to yield a low-field electron mobility of $954$ cm$^2$/Vs at 4.2 K, using $\Lambda_{el}=qn_s/\mu_0-\Lambda_{ac}^{eq}-\Lambda_{iv}^{eq}$. This value is consistent with the magnitude of electron mobilities measured by Cardoso Paz et al. in 28 nm FD-SOI MOSFETs with a thin front gate oxide at liquid-helium temperature \cite{paz2021}. The coefficient is subsequently kept constant, so that $\mu_{el}=qn_s/\Lambda_{el}$ is independent of electron temperature and drift. In actual devices, Coulomb and interface-roughness scattering may depend on electron energy. Their field-induced variation could therefore modify the effective mobility and the extracted compact parameters. The present approximation isolates the phonon-induced mobility degradation.
\begin{table}[ht]\centering\caption{Intervalley parameters used in the calculations. LA and TA denote longitudinal and transverse acoustic modes; LO and TO denote longitudinal and transverse optical modes. Energies in meV; deformation potentials in eV/\AA.}\label{tab:intervalley}\begin{tabular}{lrrrr}\toprule Mode&$E_{JR}$&$D_{JR}$&$E_{POP}$&$D_{POP}$\\\midrule gTA&12.06&0.5&10&0.3\\gLA&18.53&0.8&19&1.5\\gLO&62.04&11&62&6\\fTA&18.96&0.3&19&0.5\\fLA/LO&47.39&2&51&3.5\\fTO&59.03&2&57&1.5\\\bottomrule\end{tabular}\end{table}
\section{Stationary energy and momentum balances}
For a homogeneous stationary distribution, the Boltzmann equation, with $x$ chosen along the electron force, reads \cite{hess,ferryhot,jr}
\begin{equation}
\frac{qF}{\hbar}\frac{\partial f_i}{\partial k_x}=C_i[f].
\end{equation}
The collision operator for subband $i$ is $C_i[f]=C_i^{ac}[f]+C_i^{iv}[f]+C_i^{el}[f]+C_i^{ee}[f]$. The superscripts ac, iv, el and ee denote acoustic, intervalley, elastic and electron--electron collisions, respectively. The collision moment per unit area of a microscopic quantity $X_i(\mathbf k)$ is defined as
\begin{equation}
\mathcal M_X[C]=\sum_i g_i\int X_i(\mathbf k) C_i[f]\frac{dk_xdk_y}{(2\pi)^2}.
\end{equation}
The corresponding distribution moment is obtained by replacing $C_i[f]$ by $f_i$. Choosing $X_i=1$, $\hbar k_x$, and $E_i+\epsilon_i$ gives the particle, momentum and energy moments, respectively. The particle moment vanishes because collisions conserve electron number. Multiplying the kinetic equation by $\hbar k_x$ and integrating by parts gives $-qF\sum_i g_i\int f_i\,d^2k/(2\pi)^2=-qn_sF$. For the energy moment, the derivative of the energy replaces the derivative of momentum. Thus, one obtains
\begin{align}
\mathcal M_{\hbar k_x}[C]&=-qn_sF,\\
\mathcal M_E[C]&=-qn_sFu.
\end{align}
The second identity uses $\partial_{k_x}\epsilon_i=\hbar v_{xi}$ and $\mathcal M_{v_x}[f]=n_su$. Electron--electron collisions are assumed to conserve both total electronic energy and envelope momentum, whereas elastic scattering conserves electronic energy but relaxes momentum. Taking the momentum and energy moments of the stationary Boltzmann equation therefore yields the following coupled balance equations
\begin{align}
qn_s F&=R_{ac}+R_{iv}+\Lambda_{el}u,\label{eq:mombal}\\
qn_s Fu&=P_{ac}+P_{iv}.
\end{align}
The magnitude of the sheet current is $qn_su$ (A/m). The intervalley power $P_{iv}$ and friction $R_{iv}$ are the corresponding energy and envelope momentum losses from the intervalley collision operator, and $R_{el}=\Lambda_{el}u$ is the elastic momentum loss.
Eliminating $F$ yields a scalar root equation at each $T_e$:
\begin{equation}
\label{eq:root}P_{ac}+P_{iv}-u(R_{ac}+R_{iv})-\Lambda_{el}u^2=0.
\end{equation}
Equivalently, the internal energy balance is $uR_{el}=(P_{ac}-uR_{ac})+(P_{iv}-uR_{iv})$. Elastic scattering does not directly transfer energy to the bath, but converts ordered drift energy into internal energy. At each prescribed $T_e$, a positive root in $u$ of Eq.~\eqref{eq:root} is sought within the available collision domain. The field is reconstructed from the momentum balance; the resulting parametric pairs define $u(F)$ and $T_e(F)$. No spatial gradient, contact heat flux or lattice self-heating is included. Elastic collisions conserve electronic energy in the lattice reference frame; their contribution to the internal-energy balance arises through the loss of drift momentum. The parametric solution is restricted to the tabulated acoustic drift domain. High-temperature acoustic power and friction are interpolated from sparse finite-drift nodes; their detailed curvature is not independently established.
\subsection{Numerical implementation}
The dominant computational cost arises from the numerical integration of the collision moments over phonon wave vectors and electronic states, including the three acoustic branches and ordered intra- and intersubband transitions. Energy conservation eliminates one electronic integration variable; composite Gauss--Legendre integration panels resolve the Fermi edges. In the ground-subband acoustic conductance calculation, the nominal grid contains 128 radial points up to 3 nm$^{-1}$ and 6144 angular directions in the symmetry-reduced octant, with symmetry weights for the full integration; radial and angular refinement tests and additional angular panels are used in the low-temperature regime. The original high-temperature finite-drift acoustic integrations use 12 Gauss--Legendre points per electronic panel; selected targeted extension checks use six points with the full angular grid after electronic-order convergence tests. For the additional intervalley moments at 150--250 K, the nominal quadrature uses 24 points per energy panel and 32 angular points, with selected checks at 48 and 64 points, respectively. These quadratures are representative of the archived calculations, not a single grid for all temperature and spectral domains. The number of relevant excited subbands increases with electron temperature. Tabulated collision moments are interpolated within their available domains and the scalar balance equation is solved for drift. Small balance residuals test the root solver rather than the accuracy of the microscopic closure.
The high-temperature extension contains 202 solutions between 1000 and 2000 K for the two parameter sets. All roots were resolved, with maximum relative energy and momentum residuals of $6.34\times10^{-16}$ and $2.48\times10^{-16}$. These residuals establish numerical consistency of the interpolated balances, not accuracy of the microscopic closure. The consolidated database contains 433 points. Small gaps between the previous and extended domains are retained: 33.52--36.46 kV/cm for JR and 25.72--26.58 kV/cm for POP.

\section{High-field transport results and compact modeling}\label{sec:highfield}
\subsection{Field dependence of electron temperature}
\begin{figure*}[t]\centering\includegraphics[width=\textwidth]{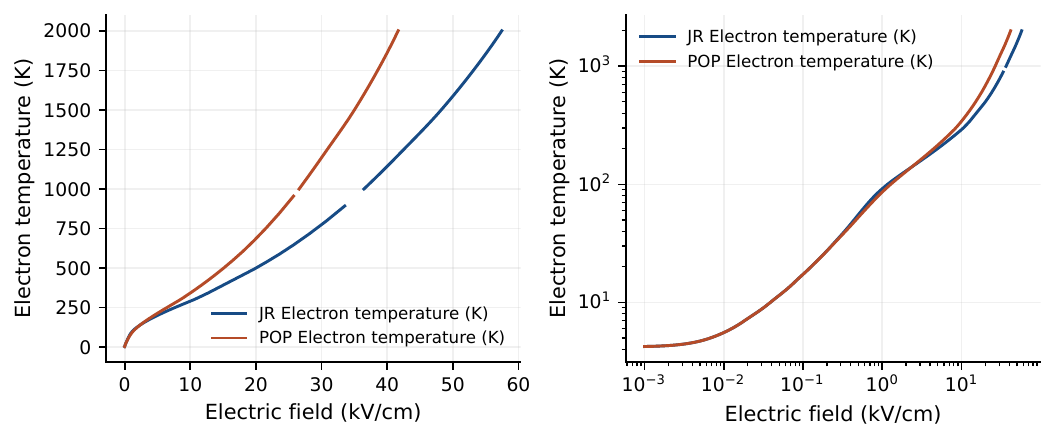}\caption{Electron temperature versus field at 4.2 K, linear and logarithmic axes. All consolidated stationary points are included. Gaps separate the independently calculated domains; no interpolation across these gaps is shown.}\label{temp}\end{figure*}

Figure~\ref{temp} shows the electron temperature as a function of the electric field. At 4.2 K, the departure of $T_e$ from $T_l$ is already substantial below 1 kV/cm. At approximately 0.1 kV/cm, the electron temperature is about 17 K for both models, and near 1 kV/cm, it is 91 K (JR) and 85 K (POP). Near 20 kV/cm, it reaches 494 K and 675 K, respectively. Near 1 kV/cm, the effective mobility is still about 917 cm$^2$/Vs, only 4\% below its low-field value (see below). It should be noted that, for a nominal 50 nm channel, 1 kV/cm corresponds to only 5 mV and 20 kV/cm to 100 mV under the uniform-field assumption. These voltage equivalents are illustrative, not predictions of the electron temperature in a real 50 nm transistor, where contact cooling and nonlocal transport may be important. Thus substantial electron heating precedes strong velocity nonlinearity. The cold lattice does not imply a cold electron gas: the limited energy transfer to phonons permits a large temperature rise even when momentum relaxation is nearly field independent. Near 20 kV/cm, the POP temperature is about 37\% higher than JR, while their drift speeds differ by only about 2\%. Electron thermometry, potentially based on noise measurements, could therefore discriminate energy-relaxation models more effectively than velocity alone, provided the relation between noise temperature and the effective electron temperature is established.

The change in slope of the electron temperature versus electric field around 1 kV/cm, particularly apparent in the right panel of Fig.~\ref{temp}, can be understood in terms of the relative contributions of intravalley acoustic and intervalley phonon scattering to energy relaxation. Below this field, energy dissipation is predominantly governed by intravalley acoustic phonons. Around 1 kV/cm, intervalley processes already account for approximately half of the total energy loss and rapidly become dominant at higher fields (see Fig.~\ref{powerfrac}). The progressive activation of these additional energy relaxation channels limits the increase in electron temperature with electric field. Interestingly, this crossover occurs while momentum relaxation is still largely dominated by elastic scattering (see Fig.~\ref{fricfrac}), further illustrating the distinct physical mechanisms governing electron heating and mobility degradation.

\subsection{Drift velocity and effective mobility}
\begin{figure*}[t]\centering\includegraphics[width=\textwidth]{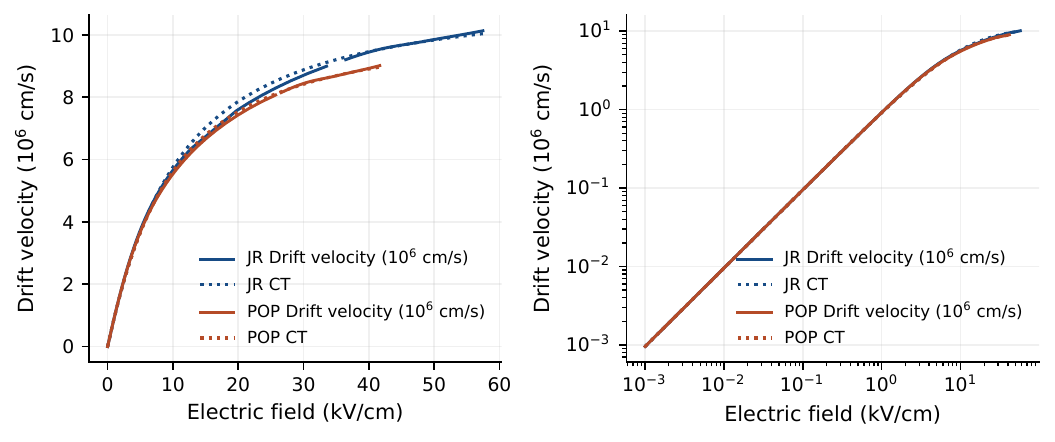}\caption{Drift velocity versus field at 4.2 K on linear and logarithmic axes; dotted curves denote compact model fits. Gaps separate the independently calculated domains.}\label{vel}\end{figure*}

Figure~\ref{vel} shows the transition from linear drift to pronounced quasi-saturation of the velocity versus field. Near 20 kV/cm, the velocities are $7.57\times10^6$ and $7.40\times10^6$ cm/s for JR and POP, respectively. At the highest computed fields, the velocities still increase, although much more slowly than in the ohmic regime. The dotted curves are the compact model fits discussed below. At 2000 K, the thermal energy reaches approximately 172 meV. Band nonparabolicity and changes in the self-consistent confinement potential may therefore become relevant; the highest-field solutions in Table~\ref{tab:highfield} should be interpreted within the parabolic-band and fixed-confinement approximations.
\begin{table*}[t]\centering\caption{Stationary high-field solutions at $T_l=4.2$ K. Velocity in $10^6$ cm/s, field in kV/cm, power in MW/m$^2$, friction in N/m$^2$.}\label{tab:highfield}\begin{tabular}{lrrrrrrrr}\toprule Model&$T_e$ (K)&$F$&$u$&$P_{ac}$&$P_{iv}$&$R_{ac}$&$R_{iv}$&$R_{el}$\\\midrule
JR&1000&36.457&9.208&76.32&2132.65&3683&13957&6350\\
JR&1200&41.347&9.525&92.59&2499.03&4376&16263&6569\\
JR&1500&48.231&9.787&127.91&2978.28&5905&19083&6750\\
JR&1750&53.141&9.970&155.10&3331.21&6891&21201&6876\\
JR&2000&57.461&10.135&181.83&3650.37&7652&23170&6990\\
POP&1000&26.577&8.151&73.77&1351.69&3137&8730&5621\\
POP&1200&30.026&8.446&89.83&1579.00&3753&10181&5825\\
POP&1500&35.004&8.688&124.39&1876.72&5087&11956&5992\\
POP&1750&38.552&8.859&151.40&2095.97&5966&13293&6110\\
POP&2000&41.667&9.017&178.00&2294.26&6661&14539&6219\\\bottomrule\end{tabular}\end{table*}

\begin{figure*}[t]\centering\includegraphics[width=\textwidth]{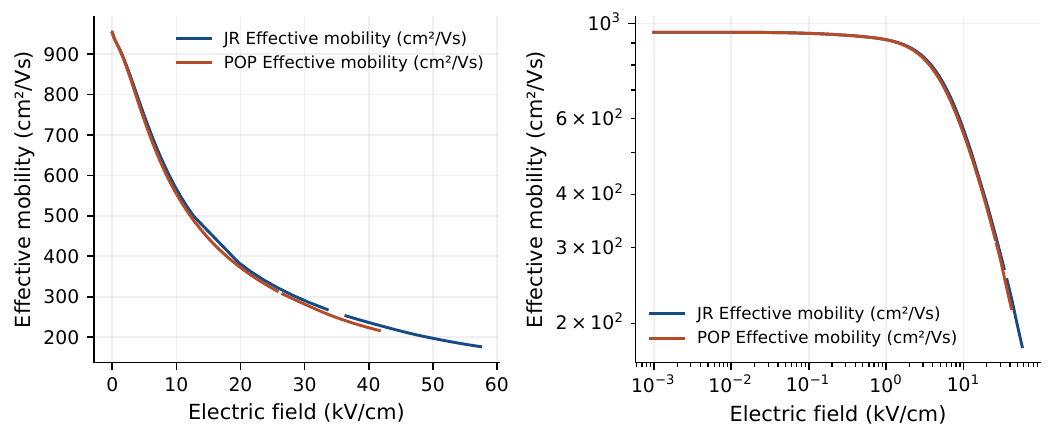}\caption{Effective mobility versus electric field at 4.2 K, including elastic scattering. Gaps separate the independently calculated domains.}\label{mob}\end{figure*}

Figure~\ref{mob} shows the variation of the effective mobility $\mu_{eff}=u/F$ with electric field. Increasing phonon friction reduces it from approximately 954 cm$^2$/Vs to 176 (JR) and 216 (POP) cm$^2$/Vs, factors of 5.4 and 4.4, at the distinct endpoints of 57 and 42 kV/cm. Its reduction reflects the increasing momentum loss to phonons as the electron gas heats and the distribution is displaced. The elastic friction coefficient remains constant in this model; the field dependence therefore originates in the acoustic and intervalley contributions. Section~\ref{sec:generalized} develops this interpretation quantitatively.

\subsection{Acoustic and intervalley scattering contributions}
\begin{figure}[t]\centering\includegraphics[width=\columnwidth]{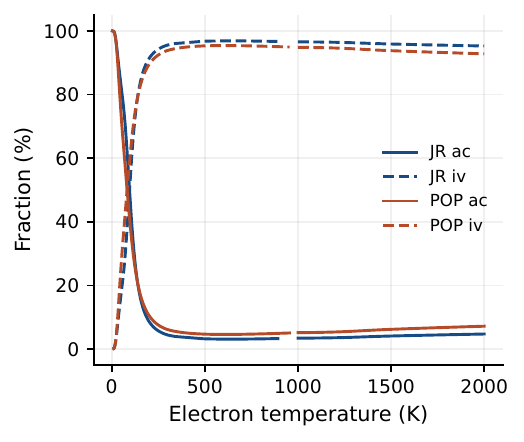}\caption{Relative acoustic and intervalley power versus electron temperature along stationary solutions. Gaps separate the independently calculated domains.}\label{powerfrac}\end{figure}

\begin{figure}[t]\centering\includegraphics[width=0.94\columnwidth]{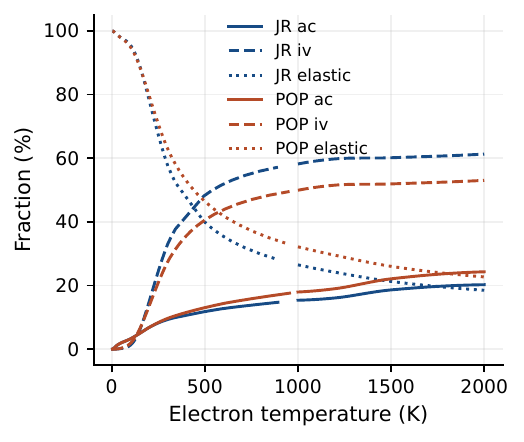}\vspace{-2mm}\caption{Relative acoustic, intervalley and elastic friction versus electron temperature along stationary solutions. Gaps separate the independently calculated domains.}\label{fricfrac}\end{figure}

\begin{figure*}[t]\centering\includegraphics[width=\textwidth]{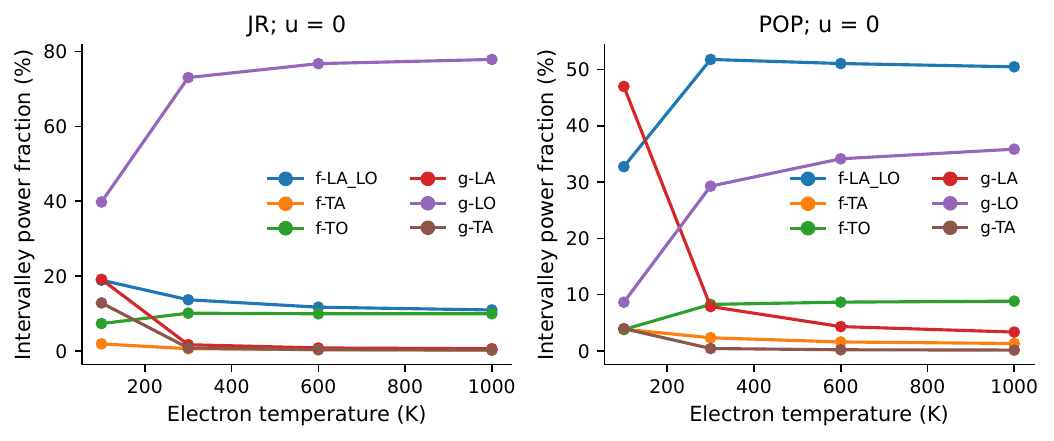}\caption{Intervalley mode power fractions at zero drift for JR and POP.}\label{modes}\end{figure*}

Figures~\ref{powerfrac} and \ref{fricfrac} separate energy and momentum relaxation along the stationary characteristics. Figure~\ref{modes} shows the relative contributions of the individual intervalley phonon modes to energy relaxation as a function of electron temperature at zero drift, rather than along the stationary field-dependent solutions.

At 2000 K, intervalley phonons contribute 95.3\% (JR) and 92.8\% (POP) of net energy dissipation, respectively. Acoustic friction nevertheless represents 20.2\% and 24.3\% of total momentum relaxation. Relative to the intervalley-plus-elastic calculation at the same electron temperature, inclusion of acoustic scattering reduces velocity by 8.3\% and 9.6\%, respectively. The distinction between energy and momentum relaxation is thus essential.
\subsection{Caughey--Thomas compact model} 
A well-known compact expression for the field dependence of the drift velocity is the Caughey--Thomas formula \cite{caughey,canali,rais}:
\begin{equation}
u(F)=\frac{\mu_0 F}{[1+(F/F_c)^p]^{1/p}},\quad F_c=v_{sat}/\mu_0.\label{eq:ct}
\end{equation}
The fitted parameter $v_{sat}$ represents the saturation velocity within this compact model, not a directly computed microscopic saturation velocity. Relative weighting preserves the low-field mobility. The full-domain fits are summarized in Table~\ref{tab:fit}. The dotted curves in Fig.~\ref{vel} show these compact model fits. The logarithmic slope $\beta=d\ln u/d\ln F$ decreases from unity in the ohmic regime toward zero at saturation; the compact model gives $\beta_{CT}=[1+(F/F_c)^p]^{-1}$. The numerical slopes reach approximately 0.16 for both parameterizations, indicating pronounced quasi-saturation. The slight subsequent increase may reflect the shared acoustic interpolation and is not established as an intrinsic physical effect.
\begin{figure}[ht]\centering\includegraphics[width=\columnwidth]{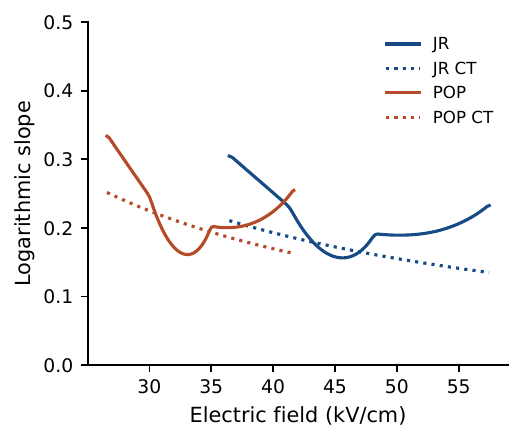}\caption{Logarithmic slopes versus electric field, compared with the compact expression. Lines guide the eye; the minimum and subsequent increase are interpolation-dependent.}\label{betafig}\end{figure}
 Figure~\ref{betafig} compares the numerical and compact slopes.
\begin{table}[ht]\centering\caption{Full-domain relative-weight compact fits.}\label{tab:fit}\begin{tabular}{lrr}\toprule Parameter&JR&POP\\\midrule $\mu_0$ (cm$^2$/Vs)&954.864&953.922\\$v_{sat}$ ($10^6$ cm/s)&11.356&10.376\\$F_c$ (kV/cm)&11.892&10.877\\$p$&1.1791&1.2195\\RMS (\%)&0.829&0.589\\Maximum error (\%)&3.411&2.030\\Points&216&217\\\bottomrule\end{tabular}\end{table}
\begin{figure}[ht]\centering\includegraphics[width=\columnwidth]{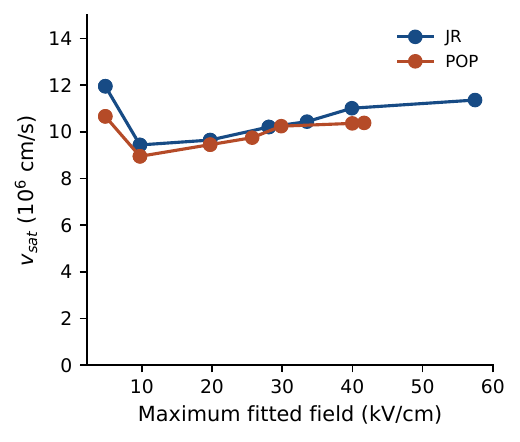}\caption{Dependence of fitted velocity asymptote on nominal field window. Full-domain endpoints differ between models.}\label{fig:windows}\end{figure}
Figure~\ref{fig:windows} illustrates the dependence of the fitted saturation velocity on the upper limit of the fitting window. The fitted saturation velocity increases by 8.88\% (JR) and 6.50\% (POP) relative to the earlier restricted-domain fits. For POP, the 40 kV/cm and full-window estimates differ by only 0.20\%, although the windows are very close. The low-field mobility is much more stable than the velocity asymptote. These observations favor reporting both the fitted velocity asymptote and the actual maximum computed velocity.
A $\pm10\%$ perturbation of acoustic friction at fixed field changes the high-field velocity by at most 1.51\% over the tested windows, but does not quantify the total uncertainty of the acoustic collision integrals.

\section{Generalized Matthiessen rule and high-field mobility modeling}\label{sec:generalized}
\subsection{Generalized Matthiessen rule}
Using Eq.~\eqref{eq:mombal}, the effective mobility $\mu_{eff}=u/F$ can be expressed as
\begin{equation}
\frac{1}{\mu_{eff}}=\frac{R_{el}}{qn_su}+\frac{R_{ac}}{qn_su}+\frac{R_{iv}}{qn_su}.
\end{equation}
Introducing the generalized partial mobilities
\begin{equation}
\mu_\alpha(T_e,T_l,u)=\frac{qn_su}{R_\alpha(T_e,T_l,u)},
\quad \alpha=el,ac,iv,
\end{equation}
we obtain the generalized Matthiessen relation
\begin{equation}
\boxed{\frac{1}{\mu_{eff}}=\frac{1}{\mu_{el}}+\frac{1}{\mu_{ac}}+\frac{1}{\mu_{iv}}.}
\label{eq:matth}
\end{equation}
This identity follows directly from the additivity of momentum losses, without a relaxation-time approximation. All partial inverse mobilities are evaluated for the same nonequilibrium distribution, rather than from separate solutions of the Boltzmann equation. At low field, $T_e\to T_l$ and $u\to0$, and the partial inverse mobilities tend to their equilibrium friction coefficients divided by $qn_s$. The generalized relation thus reduces to the usual near-equilibrium Matthiessen relation within this momentum-balance model. With constant elastic friction, subtraction of the low-field inverse mobility yields
\begin{align}
D&=\mu_{eff}^{-1}-\mu_0^{-1}=\Delta_{ac}+\Delta_{iv},\\
\Delta_j&=\frac{R_j/u-\Lambda_j^{eq}}{qn_s},\qquad j=ac,iv.
\end{align}
Consequently,
\begin{equation}
\frac{\mu_{eff}}{\mu_0}=\frac{1}{1+\mu_0(\Delta_{ac}+\Delta_{iv})}.
\end{equation}
This formulation reveals that, at a given electronic state, positive excess phonon friction produces a larger relative mobility reduction for larger initial mobility. As phonon friction dominates, the effective mobility becomes less sensitive to the elastic contribution. In a field sweep, however, both $T_e$ and $u$ depend on $\mu_0$ through the coupled balances, so $D$ need not be a universal function of field.
\subsection{Influence of the low-field mobility on high-field transport}
In the preceding sections, the low-field mobility was fixed at 954 cm$^2$/Vs. Since FDSOI MOSFET mobilities vary with device technology and scattering conditions, it is important to examine how the initial mobility affects electron heating, velocity saturation and mobility degradation. Calculations were therefore performed for $\mu_0=500$, 954, 1500, and 3000 cm$^2$/Vs, at fixed sheet density, confinement and lattice temperature (4.2 K), by recalibrating the elastic friction coefficient. This isolates the influence of elastic relaxation rather than directly simulating different device conditions.

The extended sweep uses additional intervalley moments and interpolated acoustic moments, with selected microscopic checks up to 110 km/s. Each curve contains 387 stationary solutions. The maximum relative energy and momentum residuals are $1.7\times10^{-5}$ and $2.3\times10^{-15}$, respectively. The extended acoustic domain is validated only at selected points. The fits below use fixed $\mu_0$ and a different sampling grid from Sec.~\ref{sec:highfield}.
\begin{figure*}[tp]\centering\includegraphics[width=\textwidth]{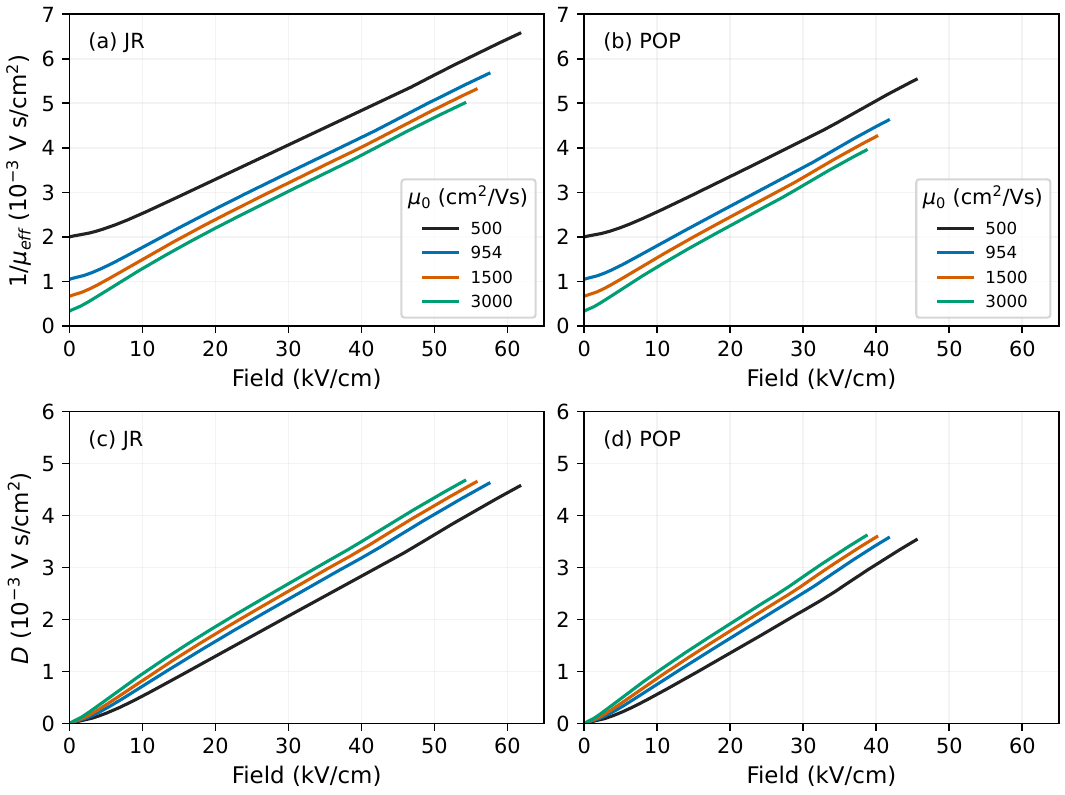}\caption{Inverse effective mobility (top) and excess inverse mobility $D$ (bottom) versus field for four low-field mobilities. JR and POP use identical axes. The curves approach nearly parallel behavior at high field but $D$ is not universal.}\label{fig:inv14}\end{figure*}
\subsection{Saturation velocity from inverse mobility characteristics}
The generalized Matthiessen relation of Eq.~\eqref{eq:matth} suggests plotting the inverse effective mobility versus field. Figure~\ref{fig:inv14} shows that both $1/\mu_{eff}$ and $D$ become nearly linear at high fields for all four initial mobilities. For the Caughey--Thomas expression, the inverse mobility satisfies
\begin{equation}
\frac{1}{\mu_{eff}^p}=\frac{1}{\mu_0^p}+\left(\frac{F}{v_{sat}}\right)^p.
\label{eq:ctinv}
\end{equation}
For $p=1$, this reduces to $1/\mu_{eff}=1/\mu_0+F/v_{sat}$, a compact Matthiessen-like form. For $p\ne1$, the addition of inverse mobility powers is empirical, not a microscopic scattering rule.

\begin{figure*}[t]\centering\includegraphics[width=\textwidth]{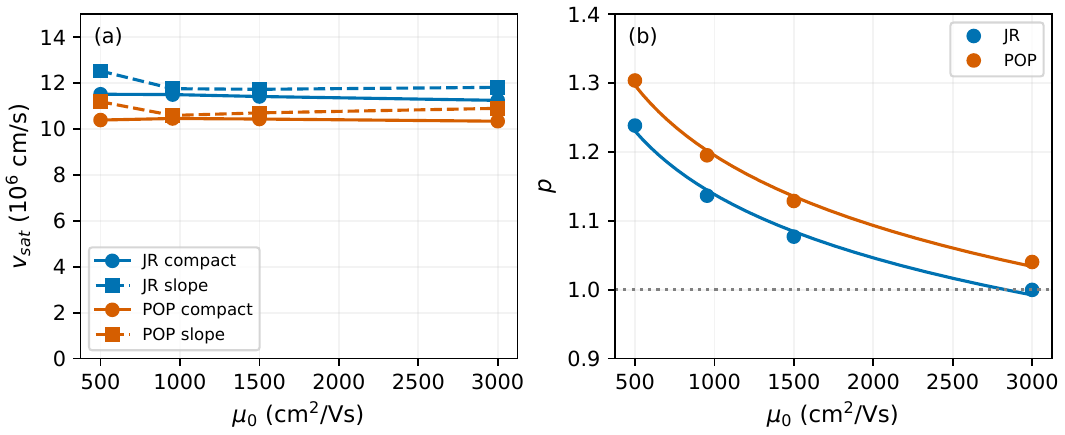}\caption{(a) Saturation velocity extracted from compact fits and inverse high-field slopes versus low-field mobility. (b) Compact exponent and empirical logarithmic fits. The velocity axis starts at zero to emphasize the weak mobility dependence.}\label{fig:par14}\end{figure*}

The near-linear high-field behavior motivates extracting a saturation velocity from the inverse slope. Fitting $1/\mu_{eff}=A+BF$ with free intercept gives $v_{sat}^{lin}=1/B$. Over 40--50 kV/cm (JR) and 30--38 kV/cm (POP), the extracted velocities are 11.73--12.53 and 10.59--11.19 in units of $10^6$ cm/s, respectively, with coefficients of determination above 0.999. Figure~\ref{fig:par14}(a) shows their weak dependence on initial mobility and compares them with the full-domain compact fits. The saturation velocities extracted from the high-field inverse-mobility slopes are slightly higher than those obtained from the full-range compact fits (see below). Both methods nevertheless reveal a weak dependence on initial mobility, consistent with the dominant role of phonon scattering at high field. The slope-based estimates refer to finite field windows.
\subsection{Mobility-dependent compact model}
\begin{figure*}[t]\centering\includegraphics[width=\textwidth]{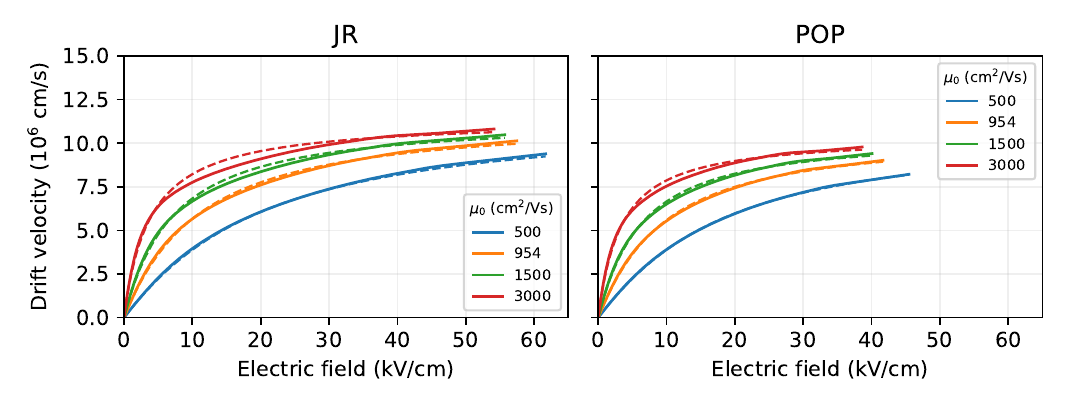}\caption{Reconstruction of the extended velocity--field characteristics with the reduced compact model for four low-field mobilities. Solid lines denote numerical results and dashed lines the compact model.}\label{fig:compact14}\end{figure*}

Using Eq.~\eqref{eq:ctinv} as a compact representation of the full inverse-mobility curves, fits to the velocity data with fixed $\mu_0$ over the extended temperature grid give $v_{sat}$ between 11.25 and 11.51 (JR) and 10.34 and 10.46 (POP), in units of $10^6$ cm/s. The exponent $p$ decreases from 1.238 to 1.000 (JR) and from 1.304 to 1.040 (POP) as mobility increases. As shown in Fig.~\ref{fig:par14}(b), this systematic decrease contrasts with the weak mobility dependence of the saturation velocity in panel (a). It motivates the empirical law
\begin{equation}
p=a-b\ln(\mu_0/\mu_{ref}),\quad \mu_{ref}=1000\ \mathrm{cm^2/Vs}.\label{eq:plaw}
\end{equation}
Using Eqs.~\eqref{eq:ct} and \eqref{eq:plaw}, together with the parameters in Table~\ref{tab:red14}, the velocity--field characteristics can be reconstructed with $\mu_0$ as the only variable device parameter. Figure~\ref{fig:compact14} shows very good agreement with the numerical characteristics for all four mobility values and both intervalley parameterizations. The relative RMS deviations are below 2.3\%, with a maximum pointwise deviation of 6.41\%. This internal reconstruction is restricted to the investigated mobility range.
\begin{table}[ht]\centering\caption{Reduced compact model parameters and relative RMS velocity errors (percent).}\label{tab:red14}\begin{tabular}{lrr}\toprule &JR&POP\\\midrule $v_{sat}$ ($10^6$ cm/s)&11.4&10.4\\ $a$&1.1383&1.1950\\ $b$&0.1328&0.1468\\\midrule  $\mu_0$ (cm$^2$/Vs) & &\\500&0.80&0.33\\954&0.99&0.65\\1500&1.42&1.01\\3000&2.24&1.67\\\bottomrule\end{tabular}\end{table}

\section{Comparison with experimental data}
\subsection{Velocity measurements}
\begin{figure}[ht]\centering\includegraphics[width=\columnwidth]{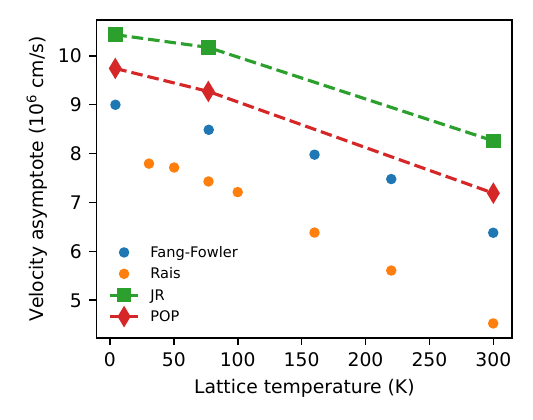}\caption{Temperature dependence of extracted saturation velocities compared with approximate graphical values from Fig. 3 of Rais et al. The JR and POP fits use the restricted $T_e\le1000$ K domain at all three lattice temperatures.}\label{expvel}\end{figure}

The purpose of this comparison is to assess the magnitude and lattice-temperature dependence of the fitted saturation velocity, rather than to validate the model against an identical device. Long-channel measurements are preferable because velocity overshoot in short channels is excluded from our homogeneous stationary description. Fang and Fowler \cite{fang} report a room-temperature saturation velocity of $(6.5\pm0.5)\times10^6$ cm/s for (100) silicon inversion layers. Rais et al. \cite{rais} distinguish source-velocity extraction from classical drain-current saturation methods. Their long-channel data and the Fang--Fowler values reproduced in their Fig. 3 are compared with the present compact model asymptotes in Fig.~\ref{expvel}.
The comparison uses a common upper electron-temperature cutoff of 1000 K at $T_l=4.2$, 77, and 300 K, rather than combining the extended 4.2 K fits with the shorter higher-temperature calculations. The corresponding JR velocity asymptotes are 10.43, 10.17 and 8.26, and the POP velocity asymptotes are 9.74, 9.27 and 7.19, in units of $10^6$ cm/s. A common electron-temperature cutoff does not imply a common field window; these fitted parameters remain dependent on the accessible range. The extracted saturation velocities decrease with increasing lattice temperature, as do the historical measurements. At 300 K the calculated values of $8.26\times10^6$ and $7.19\times10^6$ cm/s exceed the Fang--Fowler central value by about 27\% and 11\%, respectively. At low temperature the POP result is closer to the historical scale of $9\times10^6$ cm/s. Considering differences in oxide thickness, density, transverse field and extraction method, the calculated saturation velocities are in reasonably good agreement with historical measurements, particularly for POP. Both parameterizations reproduce the observed increase in saturation velocity with decreasing lattice temperature.
\subsection{Electron heating at cryogenic temperature}
Neugebauer and Landwehr \cite{neugebauer} extracted the electron temperature from the thermal damping of Shubnikov--de Haas oscillations between 1.5 and 10 K. Their amplitude decreases with increasing electron temperature according to the thermal factor $X/\sinh X$, where $X=2\pi^2 k_BT_e/(\hbar\omega_c)$ and $\omega_c$ is the cyclotron frequency. Calibration of the oscillation amplitude under thermal equilibrium conditions allows the effective electron temperature to be determined under nonohmic transport conditions. Their Fig. 2 gives the electron temperature versus longitudinal field for a (100) n-channel MOSFET at $T_l=1.75$ K. Their energy-loss analysis identifies acoustic phonons as the dominant low-temperature energy relaxation mechanism. They also report that level broadening matters for low-mobility devices (below approximately 1000 cm$^2$/Vs at 4.2 K), a relevant caution for our reference mobility of 954 cm$^2$/Vs.

The equilibrium electron--phonon thermal conductance per unit area (W m$^{-2}$ K$^{-1}$) is defined by
\begin{equation}G_{ep}(T_l)=\left.\frac{\partial P_{ac}(T_e,T_l,0)}{\partial T_e}\right|_{T_e=T_l}.\end{equation} This quantity characterizes the ability of the electron gas to transfer thermal energy to the phonon bath. It represents the power transferred per unit area and per unit electron--lattice temperature difference in the vicinity of thermal equilibrium. A small electron--phonon thermal conductance therefore results in substantial electron heating even under weak electrical excitation. A useful comparison variable is the power per electron $p_e=qFu$, rather than field alone, because the mobility differs among samples. Near thermal equilibrium, $P_{ac}\simeq G_{ep}(T_l)(T_e-T_l)$. In the ohmic regime, neglecting drift corrections to the cooling power, the energy balance becomes $qn_s\mu_0F^2\simeq G_{ep}(T_l)(T_e-T_l)$. Therefore, one obtains
\begin{equation}
T_e-T_l\simeq \frac{qn_s\mu_0 F^2}{G_{ep}},
\end{equation}
provided drift corrections to the acoustic power are negligible. This is the leading thermal approximation, not a general finite-drift identity. A quantitative comparison requires matched lattice temperature, density, mobility and magnetic-field conditions. The following comparison uses the energy-loss data of Neugebauer and Landwehr rather than a direct comparison of field-dependent electron temperatures.

\subsection{Low-temperature electron--phonon energy relaxation}
\begin{figure*}[t]\centering\includegraphics[width=\textwidth]{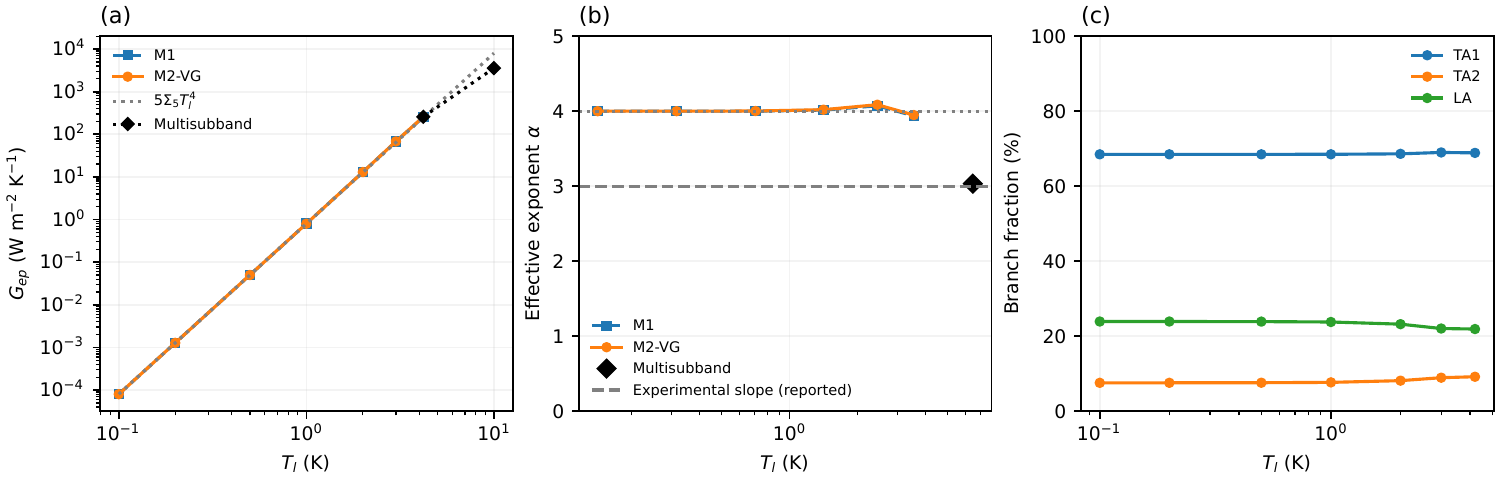}\caption{Equilibrium acoustic thermal conductance, effective logarithmic exponents and branch-resolved fractions versus lattice temperature. M1 and M2-VG use the ground-subband parabolic electron model with bare deformation potentials, respectively continuum linear acoustic phonons and microscopic harmonic acoustic phonons. The multisubband extension uses M2-VG. The cubic reference represents the published experimental exponent, not individual digitized measurements.}\label{lowt}\end{figure*}

The strong decrease of thermal conductance at cryogenic temperatures explains the sensitivity of electron temperature to weak electrical heating. In the small-heating approximation of the preceding subsection, $T_e-T_l\propto F^2/T_l^4$ at fixed mobility in the Bloch--Gr\"uneisen (BG) limit. Figure~\ref{lowt}(a) shows the calculated equilibrium acoustic thermal conductance, $G_{ep}=\partial P_{ac}/\partial T_e|_{T_e=T_l,u=0}$. Between 0.1 and 4.2 K the conductance is approximately proportional to $T_l^4$, consistent with $P_{ac}\simeq\Sigma_5(T_e^5-T_l^5)$ in the low-temperature regime, with $\Sigma_5=0.160$ W m$^{-2}$ K$^{-5}$. The M1 continuum and M2-VG microscopic models agree closely below 1 K. The M2-VG conductance at 4.2 K is 257.275 W m$^{-2}$ K$^{-1}$; the multisubband calculation gives the same value to the displayed precision. Figure~\ref{lowt}(b) gives the effective logarithmic exponents $\ln(G_2/G_1)/\ln(T_2/T_1)$ at the geometric mean of each temperature interval. Between 4.2 and 10 K the exponent decreases to 3.03, plotted at 6.48 K; it is not a local derivative at 10 K. Neugebauer and Landwehr report a cubic dependence of the near-equilibrium conductance in conventional MOS inversion layers. The change in calculated exponent at higher temperature is not sufficient to explain the discrepancy at low temperature, as discussed below. Figure~\ref{lowt}(c) shows that transverse acoustic branches account for 76--78\% of the conductance below 4.2 K, with approximately 69\% from TA1 alone. Accurate transverse polarization and coupling data are therefore important for predicting cryogenic electron cooling.
\subsection{Quantitative comparison with Neugebauer and Landwehr}
\begin{figure*}[t]\centering\includegraphics[width=\textwidth]{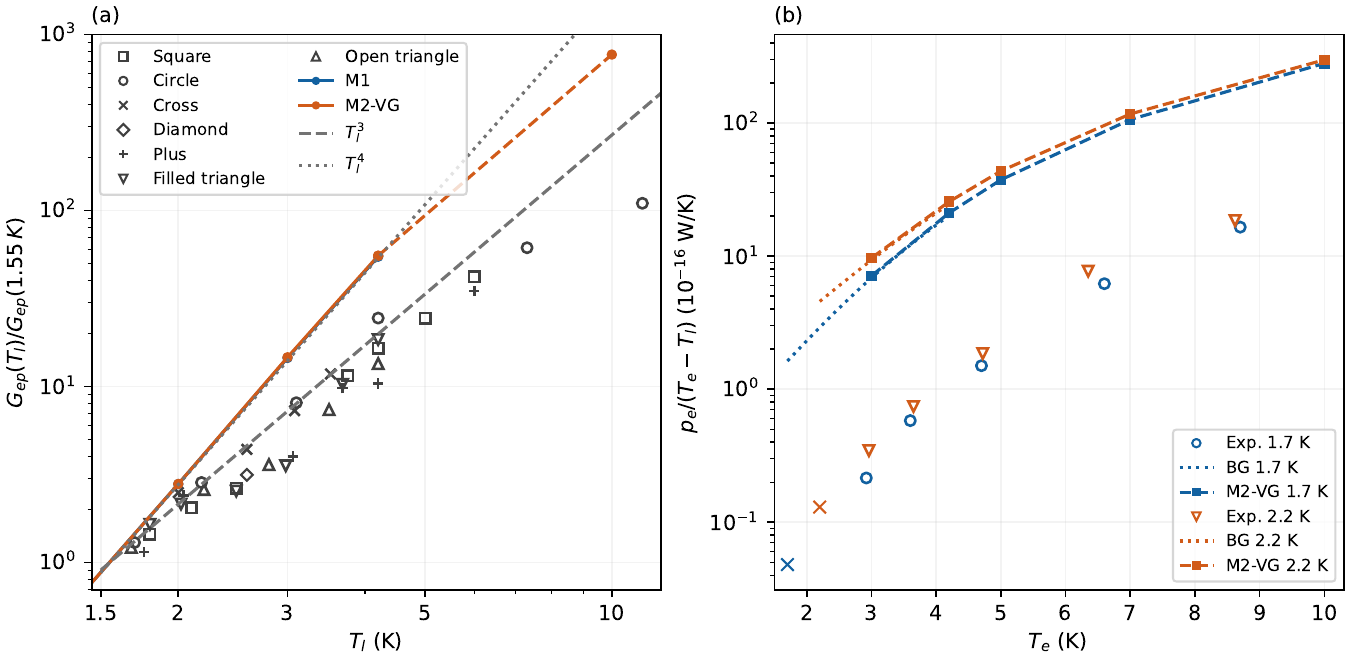}\caption{Comparison with data from Figs. 4 and 5 of Neugebauer and Landwehr. (a) Normalized equilibrium conductance; the seven experimental marker shapes identify the original sample series; solid curves are M1 and M2-VG and the dashed extension to 10 K uses the multisubband M2-VG result. The power-law guides have exponents 3 and 4. (b) Energy loss per electron divided by the electron--lattice temperature difference; open circles and triangles denote experimental data at 1.7 and 2.2 K, respectively; crosses denote extrapolated equilibrium values, dotted curves the BG fifth-power cooling approximation, and squares interpolated microscopic results (dashed lines guide the eye).}\label{nlcompare}\end{figure*}

Figures 4 and 5 of Ref.~\cite{neugebauer} were digitized to compare both the magnitude and temperature dependence of energy relaxation. Figure~\ref{nlcompare}(a) compares the 35 experimental points with the calculated equilibrium conductance normalized at 1.55 K. The normalization is obtained by shape-preserving interpolation of $\ln G_{ep}$ versus $\ln T_l$ between calculated nodes. The experimental series represent different samples and densities; they are not treated as repeated measurements of a single device. A descriptive logarithmic regression of the 30 points at $T_l\leq4.2$ K gives an exponent of 2.67 with normalization imposed, or 2.75 with a free prefactor. These values are consistent with an approximately cubic dependence.

For the absolute comparison, the experimental power is expressed per carrier. We therefore define
\begin{equation}
 H(T_e,T_l)=\frac{P_{ac}(T_e,T_l,0)}{n_s(T_e-T_l)},
\end{equation}
with the equilibrium limit $H(T_l,T_l)=G_{ep}(T_l)/n_s$. Figure~\ref{nlcompare}(b) compares the experimental data at 1.7 and 2.2 K ($n_s=3.7\times10^{12}$ cm$^{-2}$) with the present FDSOI calculation ($n_s=4.107\times10^{12}$ cm$^{-2}$). The two extrapolated equilibrium crosses, duplicated in the digitized series, are assigned once each to their respective lattice temperatures. The dotted curves represent the low-temperature fifth-power cooling approximation, restricted to $T_e\leq4.2$ K. The squares are calculated powers at available electron-temperature nodes, interpolated linearly in $T_l^5$ between neighboring lattice-temperature nodes (including the exact zero-power equilibrium condition); dashed lines are guides to the eye. These are interpolated zero-drift predictions, not new microscopic integrations at the experimental temperatures.

The extrapolated experimental equilibrium values are approximately 0.048 and 0.130 in units of $10^{-16}$ W/K per electron. The corresponding fifth-power model values are 1.63 and 4.56, respectively, implying ratios of approximately 34 and 35. The absolute discrepancy is therefore substantial even after removing the trivial sheet-density normalization. The normalized comparison tests the temperature dependence independently of the absolute scale, whereas the per-electron comparison retains the absolute coupling strength. A constant multiplicative correction could match one equilibrium value but would not reconcile the different thermal exponents. The comparison does not establish the cause of the discrepancy. Differences in confinement, magnetic-field conditions, screening and collision broadening may be relevant. Screening of long-wavelength acoustic deformation-potential components may modify both the magnitude and temperature dependence of the conductance; the different components need not be screened equally. In addition, the experimental carrier temperatures were inferred from Shubnikov--de Haas oscillations under a magnetic field, whereas the present electronic phase space is calculated at zero magnetic field. Landau quantization and level broadening may affect the phase space for phonon scattering. Their relative importance cannot be established from the present comparison. No empirical rescaling of the coupling has been applied.

The differences observed in both the magnitude and temperature dependence of energy relaxation highlight the importance of investigating additional physical mechanisms, particularly electronic screening and collision broadening, in cryogenic silicon inversion layers. The present microscopic framework provides a basis for such further investigations.
\section{Model limitations and perspectives}\label{limitations}
Smith and Butcher \cite{smithbutcher} demonstrated that screening strongly modifies acoustic phonon drag in Si inversion layers at 2--6 K. The present acoustic matrix elements are bare deformation-potential couplings; a dedicated finite-temperature multisubband screening calculation is needed to quantify its influence on energy and momentum relaxation. Their phonon-drag reduction factors cannot be directly transferred to high-field transport. At 2000 K, $k_BT_e\simeq172$ meV, so band nonparabolicity may affect the density of states, valley populations and scattering rates. The equilibrium phonon bath also excludes hot-phonon accumulation. Pop et al. \cite{pop} use nonparabolic analytic bands and dispersive phonons in bulk Monte Carlo simulations; their fitted acoustic shear potential is 6.8 eV, distinct from the 10.5 eV used here. The JR/POP comparison in this work therefore varies only intervalley parameters and must not be interpreted as a comparison of the complete bulk models. Fischetti and Laux \cite{fischetti} found that acoustic deformation-potential screening can be neglected in the nondegenerate limit, but explicitly considered dynamic screening and nonparabolicity. Their room-temperature simulations also included interface optical phonons and a bulk model for high-energy electrons. These differences are particularly relevant when the present fixed-confinement model is extended to 2000 K electron temperature.
The present results are restricted to the reference density and fixed confinement. At high electron temperature, redistribution into excited subbands, possible escape into continuum states, energy-dependent elastic scattering and deviations from a displaced Fermi distribution deserve further investigation. A full nonlinear Boltzmann calculation \cite{jr,fischetti,pop} would provide an independent test of the assumed closure. Extension to finite devices would require spatial energy transport, contact boundary conditions and a lattice thermal model.
\section{Summary and conclusions}
A microscopic hot-electron transport model has been developed for stationary homogeneous high-field transport in ultrathin FDSOI MOSFETs. The approach combines quantum confinement, multisubband Fermi--Dirac statistics, a displaced electron distribution and acoustic, intervalley and elastic scattering within coupled energy and momentum balances.

At a lattice temperature of 4.2 K, substantial electron heating is predicted at fields for which the velocity-field characteristic remains approximately linear. This highlights the strong decoupling of electron and lattice temperatures. The displaced distribution also predicts preferential occupation of valleys with larger longitudinal mass, through the effective subband-edge shift at fixed confinement. The calculated electron temperatures are sensitive to the intervalley deformation-potential parameterization, whereas drift velocities remain relatively close over a substantial field range. Electron thermometry may therefore provide a complementary test of scattering models.

Intervalley phonons dominate energy relaxation at high electron temperatures, whereas acoustic phonons retain a significant contribution to momentum relaxation. In the low-temperature BG regime, the electron--phonon thermal conductance follows an approximately fourth-power temperature dependence, with transverse acoustic phonons providing the dominant contribution. Comparison with historical measurements reveals similar qualitative temperature trends, but a lower experimental thermal exponent and an approximately 34--35-fold difference in near-equilibrium cooling per electron at 1.7--2.2 K. The qualitative agreement is encouraging, although the unscreened model predicts substantially larger cooling rates than those inferred experimentally and the origin of this discrepancy remains unresolved.

The velocity-field characteristics exhibit pronounced quasi-saturation and are accurately represented by a Caughey--Thomas expression. The fitted saturation velocities are of order $10^7$ cm/s, with relative RMS deviations below 0.83\%. These parameters are extrapolated asymptotes of the compact model rather than established microscopic saturation velocities.

The generalized Matthiessen identity separates the elastic and phonon momentum contributions at the same nonequilibrium state. The extended mobility sweep shows nearly parallel inverse-mobility curves at high field and motivates a constant compact saturation velocity with a mobility-dependent exponent. The reduced model reproduces the eight calculated curves with RMS errors below 2.3\%, for low-field mobilities of 500--3000 cm$^2$/Vs, at fixed confinement, $n_s=4.1\times10^{12}$ cm$^{-2}$ and $T_l=4.2$ K.

The results provide a physical framework for interpreting non-Ohmic transport and electron heating in cryogenic FDSOI devices. Further work should address screening, band nonparabolicity, energy-dependent elastic scattering and the validity of the displaced Fermi--Dirac approximation at very high fields.
\section*{Acknowledgment}
The author acknowledges the extensive use of ChatGPT (OpenAI) as an AI-assisted research tool throughout this work, including assistance in the development of physical models, mathematical derivations, numerical algorithms, Python code implementation, analysis and interpretation of simulation results, and preparation of the manuscript and figures. The scientific objectives, modeling choices, numerical simulations, and final assessment of the results were conducted under the author's supervision. The author takes full responsibility for the scientific accuracy, originality, and integrity of the work.
\section*{Data availability}
The data that support the findings of this study are available from the corresponding author upon reasonable request.

\end{document}